\documentclass[14pt]{extarticle}

\usepackage[
  a4paper,
  top=2cm,
  bottom=2cm,
  left=2cm,
  right=2cm
]{geometry}

\usepackage{fontspec}
\usepackage[bold-style=upright]{unicode-math}
\usepackage{polyglossia}
\setmainlanguage{english}
\usepackage{amsmath}
\usepackage{microtype}
\usepackage{siunitx}
\usepackage{csquotes}
\usepackage{setspace}
\usepackage{graphicx} 
\graphicspath{ {images/} }
\usepackage[hidelinks]{hyperref}

\usepackage[
  backend=biber,
  style=authoryear,
  sorting=nyt,
  maxcitenames=1,
  maxbibnames=3,
  uniquelist=false,
  uniquename=init,
  dashed=false,
  giveninits=true,
  ibidtracker=false,
  idemtracker=false,
  opcittracker=false,
  loccittracker=false,
  dateabbrev=false,
  urldate=long,
  doi=true,
  isbn=false,
  url=true,
  eprint=false,
  language=auto,
  autolang=other,
  bibencoding=utf8,
]{biblatex}

\title{\textbf{Effect of hydroxyl ligand deformation on P,T-odd parameters in LuOH\textsuperscript{+}}}
\author{%
  I.~P.~Kurchavov\textsuperscript{1}\thanks{E-mail: igorkurchavov58@gmail.com}\and
  L.~V.~Skripnikov\textsuperscript{1,2}\thanks{E-mail: leonidos239@gmail.com}\and
  A.~N.~Petrov\textsuperscript{1,2}\thanks{E-mail: alexsandernp@gmail.com}%
}
\date{}

\begin{document}

\selectlanguage{english}

\maketitle

\begin{center}\small
  \textsuperscript{1}Petersburg Nuclear Physics Institute named by B.~P.~Konstantinov of National Research Centre ``Kurchatov Institute'',\\
  1 Orlova roshcha mcr., Gatchina, Leningrad region, 188300, Russia\\[2pt]
  \textsuperscript{2}St.~Petersburg State University, 7/9 Universitetskaya nab., St.~Petersburg, 199034, Russia
\end{center}

\begin{abstract}
    A full three-dimensional rovibrational calculation for LuOH$^+$ is used to calibrate an effective two-dimensional model for the bending dynamics of the Lu--OH system. The effective parameters $\mu$ and $\mu_{\mathrm{OH}}$ are fitted to reproduce the rotational constant $B$ and the bending $\ell$-doubling constant obtained from the 3D reference calculation for $(010)$ state. The optimized values for reduced masses $\mu$ and $\mu_{\mathrm{OH}}$, give a combined calibration error below $0.01\%$. With these parameters fixed, the reduced Hamiltonian is applied to parity- and time-reversal-violating polarization coefficients of LuOH$^+$.
\end{abstract}

\section{Introduction}
Precision measurements of parity ($P$) and time-reversal ($T$) violating effects in molecules provide a sensitive probe of physics beyond the Standard Model \parencite{Fukuyama2012}. Such measurements can constrain fundamental $CP$-violating parameters ($C$ -- charge conjugation), including the electron electric dipole moment (eEDM) and nuclear $P,T$-odd moments such as the magnetic quadrupole moment (MQM), which is related to underlying sources of hadronic $CP$ violation, including the QCD $\theta$ term and nucleon electric dipole moments. In particular, nucleon EDMs can induce $P,T$-odd currents that contribute to the nuclear MQM \parencite{khriplovich1976}. Direct $CP$ violation has been observed in baryon decays \parencite{lhcbcollaborationObservationCharge2025}.

A molecular Hamiltonian can be separated into parts that are even and odd under $P$ and $T$ transformations. The $P,T$-even part determines the ordinary electronic, vibrational, and rotational structure of the molecule. A detailed understanding of this structure and of other interactions is also essential for identifying and suppressing systematic effects.\parencite{caldwellSystematicStatisticalUncertainty2023,Petrov:15,Petrov:18, petrovNumericalEvaluation2023,petrovRevisitingMathcalTmathcalPoddSpinrotational2023}. The much smaller $P,T$-odd contribution produces state-dependent energy shifts that can be accessed experimentally through high-precision spectroscopy. In particular, the contributions of the eEDM and MQM can be disentangled only by combining several observables, exploiting their different dependences on the molecular state. It is therefore important to identify molecular states with enhanced sensitivity to the interactions of interest and to understand how the underlying rovibrational structure determines the corresponding polarization coefficients \parencite{petrov2022sensitivity}.

Heavy diatomic molecules with $\Omega$-doubling have proven to be particularly attractive for eEDM searches because the closely spaced opposite-parity states enable efficient polarization while providing strong suppression of several systematic effects. The current most stringent limit on the eEDM was obtained using spinless trapped $\mathrm{HfF^+}$ ions \parencite{JILA23}, while experiments aimed at searching for nuclear MQM effects have also been proposed. Triatomic molecules provide an alternative class of systems. In particular, bending vibrations can give rise to $\ell$-doubling in the ground electronic state, producing pairs of closely spaced opposite-parity states that can be efficiently polarized and can offer favorable suppression of systematic effects. The availability of laser-coolable triatomic molecules further increases their experimental appeal.

The $^{175}\mathrm{LuOH^+}$ cation is a promising system for such studies \parencite{maisonMathcalTmathcalPoddEffectsMathrmLuOH2022,maisonSearchMathcalCPviolatingNuclear2020}, combining a heavy nucleus with a low-lying bending manifold and a well-resolved $\ell$-doublet structure \parencite{jadbabaieCharacterizingFundamentalBending2023}. A full three-dimensional rovibrational calculation \parencite{zakharovaImpactLigandDeformation2022,kurchavovImpactLigand2025} provides a reference description of the molecular structure and yields effective spectroscopic quantities such as $B(010)$ and $\ell(010)$. However, fully three-dimensional calculations become computationally expensive when a large number of rovibrational and hyperfine states  together with external-field strengths needs to be considered. In this work, we therefore construct an effective two-dimensional model that retains the essential bending dynamics while substantially reducing the computational cost. The parameters of the reduced model are chosen to reproduce the relevant spectroscopic properties of the full three-dimensional calculation, providing an efficient approach for subsequent studies of $P,T$-odd effects in $^{175}\mathrm{LuOH^+}$.

\section{Methods}
\subsection{Rovibrational structure and $P,T$-odd coefficients}
We start from a full 3D rovibrational Hamiltonian written in Jacobi coordinates:
\begin{equation}
\hat{\symbf{H}}_{\symrm{3D}} = -\frac{\hbar^2}{2\mu_R}\frac{\partial^2}{\partial R^2} -\frac{\hbar^2}{2\mu_r}\frac{\partial^2}{\partial r^2} + \frac{\hat{\symbf{L}}^2}{2\mu_R R^2} + \frac{\hat{\symbf{j}}^2}{2\mu_r r^2} + V_{\mathrm{3D}}(R,r,\theta),
\end{equation}
where $R$ is the Lu--OH separation, $r$ is the OH bond length, $\theta$ is the bending angle, $\hat{L}$ is the end-over-end angular momentum, and $\hat{j}$ is the OH internal angular momentum. The electronic potential $V_{\mathrm{3D}}(R,r,\theta)$ is obtained from relativistic coupled-cluster calculations on a dense 3D grid, and the nuclear Schr\"odinger equation is solved to extract the rotational constant $B(010)$ and the bending $\ell$-doubling parameter $\ell(010)$.

To reduce the computational cost, we introduce a simplified 2D model in which the OH bond length is frozen and the dynamics is described by the Lu--OH separation and the bending angle. The reduced Hamiltonian in molecular coordinate system is \parencite{kurchavovNuclearMagneticQuadrupole2023}
% \begin{equation}
% \hat{H}_{2D}(\mu,\mu_{\mathrm{OH}}) = -\frac{\hbar^2}{2\mu}\frac{\partial^2}{\partial R^2} + \frac{\hat{L}^2}{2\mu R^2} + \frac{\hat{j}^2}{2\mu_{\mathrm{OH}} r_e^2} + V_{2D}(R,\theta),
\begin{equation}
  % \end{equation}
\hat{\symbf{H}}_{\symrm{2D}}(\mu,\mu_{\mathrm{OH}})=-\frac{\hbar^2}{2\mu}\frac{\partial^2}{\partial R^2}+\frac{(\hat{\symbf{J}} -\hat{\symbf{J}}^{e-v} )^2}{2\mu R^2}+\frac{(\hat{\symbf{J}}^{v})^2}{2\mu_{OH}r_e^2}+ V_{\mathrm{2D}}(R,\theta,r_e),
\label{Hmolf2}
\end{equation}
where $r_e$ is the equilibrium OH bond length, $\hat{\symbf{J}}$ is the total angular momentum of the molecule, $\hat{\symbf{J}}^{e-v}$ is the electronic-vibrational part of the angular momentum, $\hat{\symbf{J}}^{v}$ is the vibrational angular momentum, and $V_{\mathrm{2D}}(R,\theta)$ is a reduced two-dimensional potential obtained by projecting the original 3D surface onto the $(R,\theta)$ coordinates \parencite{kurchavovNuclearMagneticQuadrupole2023}. A new 2D surface was constructed by expanding the original potential and locating its minimum,
\begin{equation}
    V(R,r,\theta) = \left.(C_{nlm}r^m + \dots + C_{nl0}r^0)\,R^n\theta^l + \dots\right\vert_{r=r_{\mathrm{min}}}
\end{equation}
and the effective parameters $\mu$ and $\mu_{\mathrm{OH}}$ were then optimized by minimizing the loss function
\begin{equation}
\text{loss} = \sqrt{(\delta B(010))^2 + (\delta \ell(010))^2} .
% \delta = \sqrt{(\Delta B_e)^2 + (\Delta \ell)^2}.
\end{equation}
where $\delta f$ means $(f-f_0)/f_0\cdot 100$, $f_0$- target value.
The aim of this calibration is to reproduce the principal spectroscopic quantities of the full 3D calculation with a significantly smaller computational cost. 

The Hamiltonian in molecular coordinate system for the hyperfine interaction of electrons with Lu and H nuclei reads 
\begin{equation}
\begin{aligned}
 \hat{\symbf{H}}_{\rm hfs} = 
- { g}_{\rm H} {\bf \rm I^H} \cdot
 \sum_a\left(\frac{\symbf{\alpha}_{2a}\times \mathbf{r}_{2a}}{r_{2a}^3 }\right) 
-{ g}_{\rm Lu}{\mu_{N}} {\bf \rm I^{Lu}} \cdot
\sum_a\left(\frac{\symbf{\alpha}_a\times \mathbf{r}_{1a}}{{r_{1a}}^3}\right) \\
-e^2 \sum_q (-1)^q \hat{Q}^2_q({\bf \rm I^{\rm Lu}}) \sum_a \sqrt{\frac{2\pi}{5}}\frac {Y_{2q}(\theta_{1a}, \phi_{1a})}{{r_{1a}}^3}
\end{aligned}
\end{equation}
where
${ g}_{\rm Lu}$ and ${ g}_{\rm H}$ are the
 g-factors of the lutetium and hydrogen nuclei, $\symbf{\alpha}_a$
 are the Dirac matrices for the $a$-th electron, $\mathbf{r}_{1a}$ and $\mathbf{r}_{2a}$ are their
 radius-vectors in the coordinate system centered on the Lu and H nuclei,
 $\hat{Q}^2_q({\bf \rm I^{\rm Lu}})$ is the quadrupole moment operator for $^{175}$Lu nucleus, $I^{\rm Lu}=7/2$, $I^{\rm H}=1/2$ are nuclear spins for $^{175}$Lu and $^{1}$H.

The Stark Hamiltonian
\begin{equation}
 \hat{ \symbf{H}}_{\rm ext} =   -\mathbf{D} \cdot \mathbf{E}
\end{equation}
describes the interaction of the molecule with the external electric field, and
{\bf D} is the dipole moment operator.

Wave functions, rovibrational energies and hyperfine structure were obtained by numerically diagonalizing the Hamiltonian over the basis set of electronic-rotational-vibrational-nuclear spins wave functions:
\begin{equation}
 \Psi_{\Omega m\omega}\chi_{\nu_1}(R)P_{\ell m}(\theta)\Theta^{J}_{M_J,\omega}(\alpha,\beta)U^{\rm H}_{M^{\rm H}_I}U^{\rm Lu}_{M^{\rm Lu}_I}
\label{basis}
\end{equation}
Here 
 $\Theta^{J}_{M_J,\omega}(\alpha,\beta)=\sqrt{(2J+1)/{4\pi}}D^{J}_{M_J,\omega}(\alpha,\beta,\gamma=0)$ is the rotational wave function,
 $D^{J}_{M_J,\omega}$ is the Wigner function,
 $\alpha,\beta$ correspond to azimuthal and polar angles of the molecular $z$ axis (directed from Lu to the center of mass of the OH group), $U^{\rm H}_{M^{\rm H}_I}$ and $U^{\rm Lu}_{M^{\rm Lu}_I}$ are the hydrogen and lutetium nuclear spin wave functions, $M_J$ is the projection of the molecular (electronic-rotational-vibrational) angular momentum $\hat{\bf J}$ on the lab axis, $\omega$ is the projection of the same momentum on $z$ axis of the molecular frame, $M^{\rm H}_I$ and $M^{\rm Lu}_I$ are the projections of the nuclear angular momenta of hydrogen and lutetium on the lab axis, $P_{\ell m}(\theta)$ is the associated Legendre polynomial, $\ell$ is the vibration angular momentum and $m$ is its projection on the molecular axis, $\Omega$ is the projection of the total electronic angular momentum on the molecular axis $z$ for linear configuration. $\Psi_{\Omega m\omega}$ is the electronic wave function.
  % (see Ref. \cite{Petrov:2022} for details).

 In this calculation functions with $\omega - m = \Omega = \pm 1/2$, $\ell=0-30$  and $m=0,\pm 1, \pm 2$, $J=1/2,3/2,5/2$  were included in the basis set (\ref{basis}).
The ground vibrational state $\nu_2=0$ corresponds to $m=0$,
the first excited bending mode $\nu_2=1$ to $m=\pm 1$, the second excited bending mode has states with $m=0, \pm2$ etc.

Neither the electron electric dipole moment (eEDM) nor the magnetic quadrupole moment (MQM) is measured directly in experiment. The interaction of the eEDM with the effective electric field inside a molecule leads to energy shifts of the molecular levels,
\begin{equation}
\delta E_e = d_e E_{\mathrm{eff}} P_e,
\label{eq:edm}
\end{equation}
where $d_e$ is the value of the electron electric dipole moment, $E_{\mathrm{eff}}$ is the effective electric field acting on the electron inside the molecule (a quantity obtained from molecular calculations), and $P_e$ is the ($P,T$-odd) polarization of the molecule by the external electric field. Note that $P_e$ in Eq.~(\ref{eq:edm}) is, in general, not equal to the mean value of the projection of the unit vector $\hat{z}$ along the molecular axis on the direction of the external electric field.

The energy shift due to the MQM reads
\begin{equation}
\delta E_M = M W_M P_M ,
\label{eq:mqm}
\end{equation}
where $M$ is the value of the MQM, $W_M$ (analogous to $E_{\mathrm{eff}}$) is determined by the electronic structure of the molecule, and $P_M$ (analogous to $P_e$) is a dimensionless constant (the polarization).

The contributions of the eEDM and MQM can be distinguished owing to the different dependence of $P_e$ and $P_M$ on the hyperfine-structure level (while $E_{\mathrm{eff}}$ and $W_M$ are, to very good accuracy, the same for all rovibrational-hyperfine levels of the ground electronic-vibrational state). Performing measurements on at least two different hyperfine-structure levels (provided that $P_e$, $E_{\mathrm{eff}}$, $P_M$ and $W_M$ are known) then allows one to separate the eEDM and MQM contributions.

The values of $E_{\mathrm{eff}}$ and $W_M$ were obtained in previous molecular calculations. 
The calculation of $P_e$ and $P_M$ for various hyperfine-structure levels is the main task of the present work.

\subsection{Spin rotation electronic matrix element}
The required electronic-vibrational matrix elements for calculation of the molecular and hyperfine interaction except parameter
\begin{equation}
p = \frac{\langle \Omega= 1/2 |\hat{J}^{e}_+|\Omega=-1/2 \rangle}{2\mu R^2}
\label{eq:sp}
\end{equation}
describing spin-rotation interaction, are taken from Ref.~\parencite{maisonMathcalTmathcalPoddEffectsMathrmLuOH2022}.
\(\hat{J}^{e}_+\) in eq. (\ref{eq:sp}) is centered in nuclear center of mass (see, e.g., Ref.~\parencite{zakharovaImpactLigandDeformation2022}). 
We used the valence part of the generalized relativistic effective core potential (GRECP) operator \parencite{Titov1999,Mosyagin2010,Mosyagin2016} to model the interaction of the 28 inner-core electrons of Lu with the remaining electrons of the LuOH\textsuperscript{+} cation. Dyall's ae4z basis set was used for Lu \parencite{Gomes2010,Dyall2012}, and Dyall's ae3z basis sets were used for O and H \parencite{Dyall2016}. Since the GRECP method was used, tight Gaussian primitives with exponents greater than $10^4$ were removed from the Lu basis set. All calculations were performed at the equilibrium geometry, with a virtual-orbital energy cutoff of 150~Hartree. The coupled cluster electronic-structure calculations were performed using the \textsc{dirac} program~\parencite{gomesDIRAC192019,Saue2020}. Matrix elements of the electronic angular momentum were calculated using the \textsc{oneprop} code developed in Ref.~\parencite{Skripnikov2016}. % NOTE: синий текст — проверить/поправить Лёне

\section{Results}

\begin{figure}[h]
  \includegraphics[width=\linewidth]{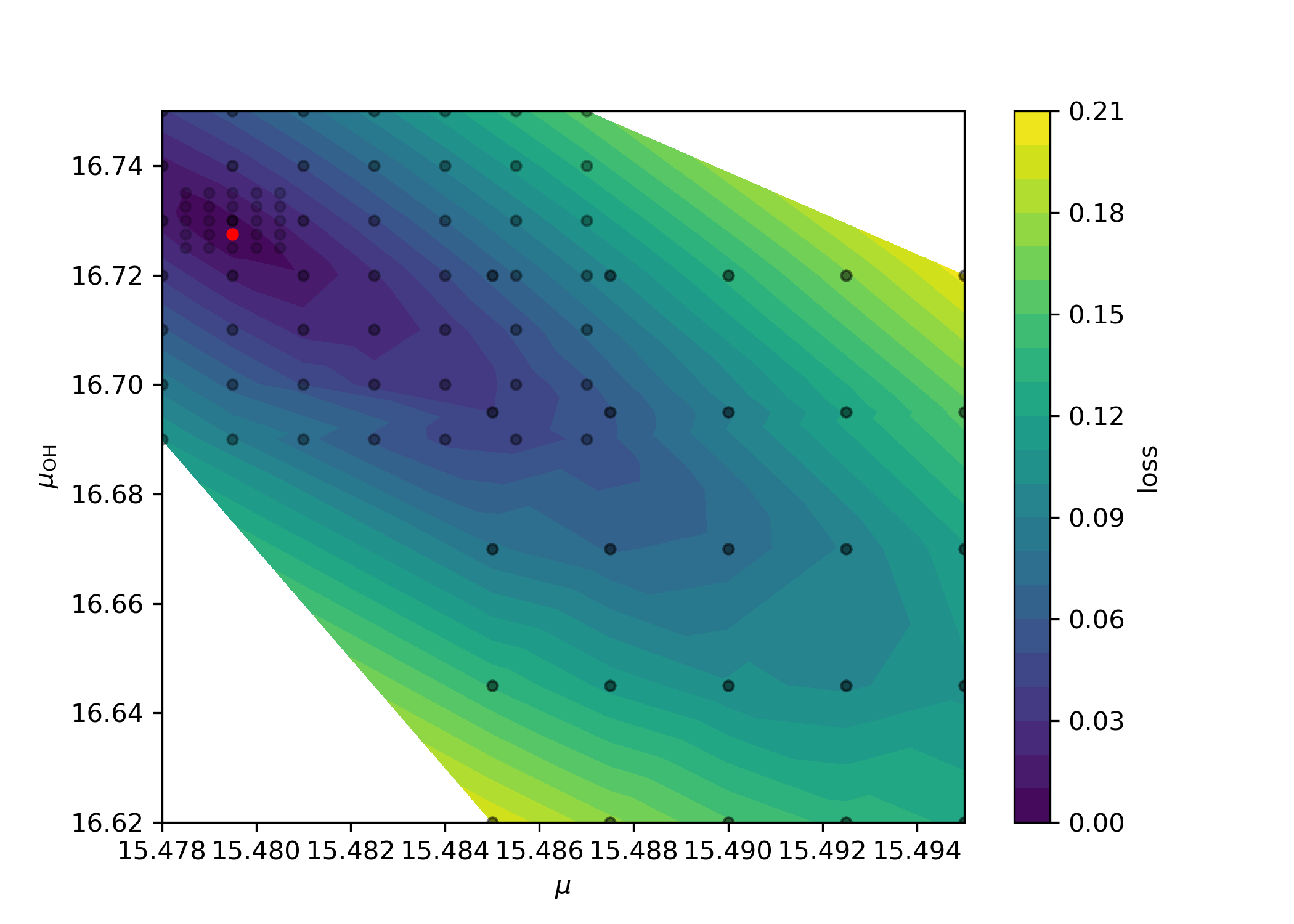}
  \caption{Calibrated effective model parameters for LuOH$^+$.}
  \label{fig:opt_search}
\end{figure}

The minimum of the 3D potential $V_{\mathrm{3D}}$ was found at approximately $r_{\mathrm{min}} = 1.809$ a.u. for the combined 1c/HBas + OH + SO result obtained at the CCSD(T) level of theory and then decomposed to $V_{\mathrm{2D}}(r_{\mathrm{min}})$.
Optimization starts with initial values $\mu=15.496603$ and $\mu_{\mathrm{OH}}=19.536689$, which give $B_{\textrm{2D}}(010)=0.2872$ cm$^{-1}$ and $\ell_{\textrm{2D}}(010)=24.09$ MHz, compared with the reference values $B_{\textrm{3D}}(010)=0.2868$ cm$^{-1}$ and $\ell_{\textrm{3D}}(010)=25.72$ MHz \parencite{kurchavovImpactLigand2025}. The corresponding relative deviations are $0.14\%$ for $B_{\textrm{2D}}(010)$ and $6.34\%$ for $\ell_{\textrm{2D}}(010)$, with the latter providing the main contribution to the loss function.
Changing $\mu$ primarily affects $B_{\mathrm{2D}}(010)$, while changing $\mu_{\mathrm{OH}}$ primarily affects $\ell_{\mathrm{2D}}(010)$. For calibration, it is preferable to use optimization methods capable of evaluating multiple parameter values simultaneously, such as genetic algorithms. The part of the resulting optimization search is depicted in Fig. \ref{fig:opt_search} and yields the final values $\mu=15.4795$ and $\mu_{\mathrm{OH}}=16.7275$, with a combined deviation below $0.0105\%$. The final $\mu$ changes by only $0.11\%$, whereas $\mu_{\mathrm{OH}}$ decreases by $14.38\%$ to reproduce the reference value of $\ell_{\textrm{3D}}(010)$.

In addition, the spin-rotation electronic matrix element 
\[
p = \frac{\langle \Omega= 1/2 |\hat{J}^{e}_+|\Omega=-1/2 \rangle}{2\mu R^2}
\]
was clarified and applied to obtain new values of polarization coefficients, $R=3.64717246$ a.u. 

The results obtained using the relativistic Hartree--Fock (HF) method, coupled cluster with single and double excitations, CCSD, and coupled cluster with single, double, and perturbative triple excitations, CCSD(T), are given in Table~\ref{tab:spin-rotation}.

\begin{table}[htbp]
\centering
\caption{Electronic matrix element $\langle1/2|\hat{J}^{e}_+|-1/2\rangle$ for LuOH\textsuperscript{+} at the equilibrium geometry, calculated using Dyall's ae4z basis set for Lu and ae3z basis sets for O and H.}
\label{tab:spin-rotation}
\begin{tabular}{lc}
\hline
Method & $\langle 1/2|\hat{J}^{e}_+|-1/2\rangle$ \\
\hline
HF & 0.993 \\
CCSD & 0.990 \\
CCSD(T) & 0.991 \\
\hline
\end{tabular}
\end{table}

The results indicate that electron correlation has only a small effect on this matrix element. Replacing the ae4z basis set for Lu with the smaller ae3z basis set leaves the CCSD(T) value unchanged at the reported precision (0.991). These comparisons support convergence with respect to both basis-set size and the treatment of electron correlation at the precision reported here.

\begin{figure}[h]
  \label{fig:energies}
  \includegraphics[width=0.5\linewidth]{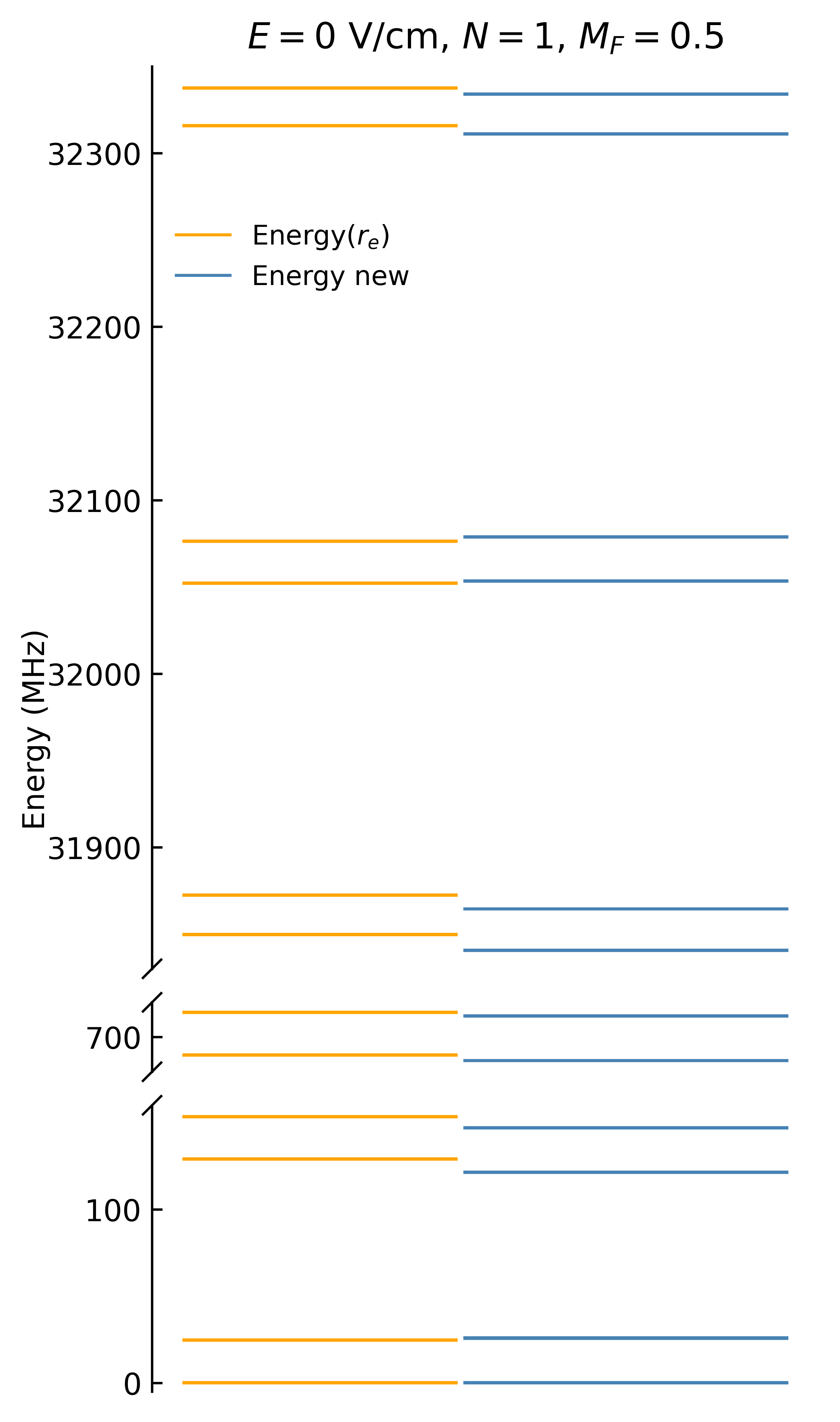}
  \caption{Calculated energies for $N=1$ LuOH$^+$ bending levels in zero electric field. }
\end{figure}

With these parameters fixed, the reduced Hamiltonian was used to compute the energies and polarization coefficients for the relevant bending states taking into account nuclear spins. 
The comparison of the energy levels obtained using the previous and refined
values of the spin-rotation matrix element shows that the refinement does not
lead to a qualitative modification of the level structure. As illustrated in Fig. \ref{fig:energies}, the ordering and overall pattern of the calculated
levels remain unchanged, while only small shifts between the corresponding
levels are observed. 

\begin{figure}[tbp]
  \includegraphics[width=\linewidth]{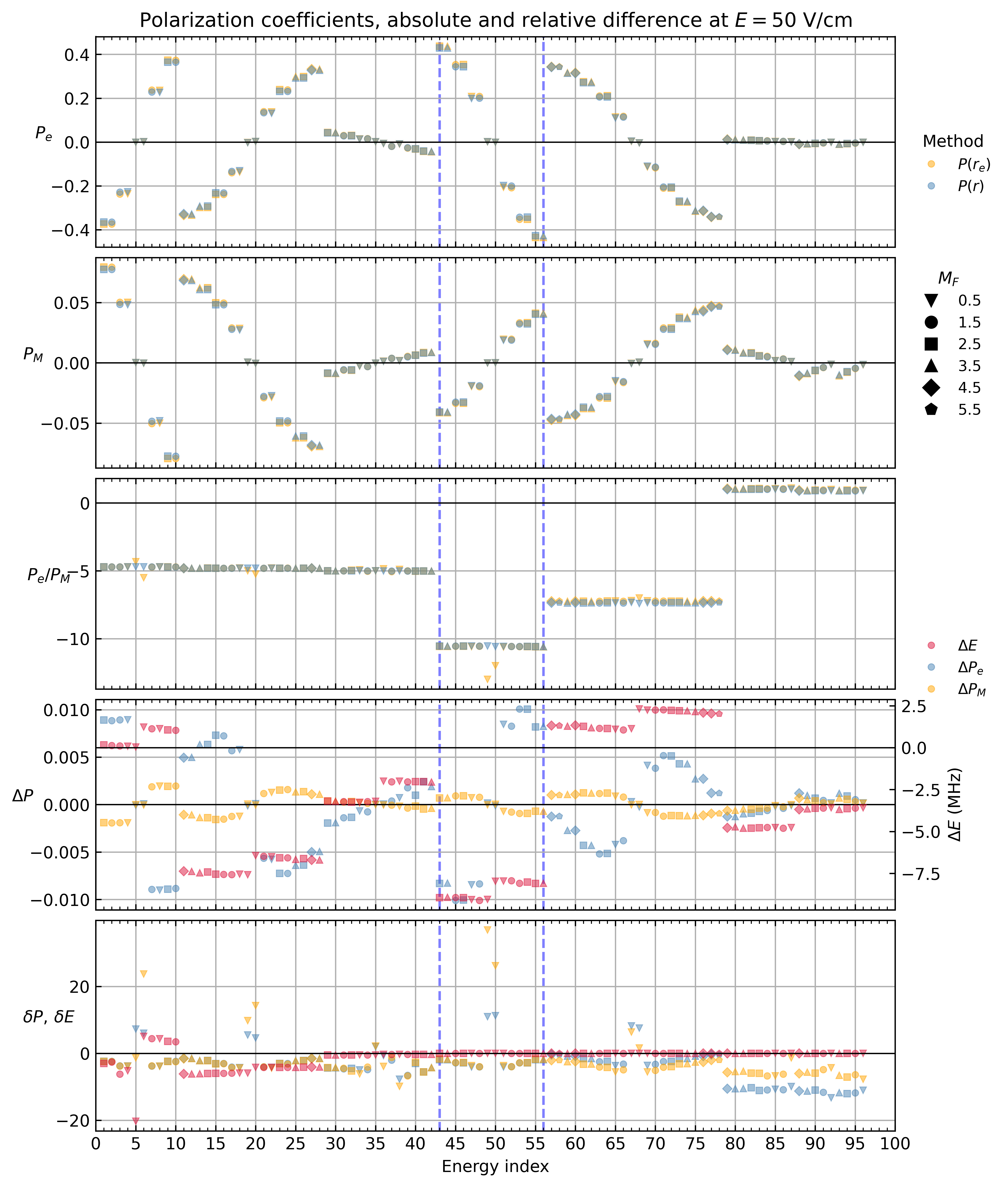}
  \caption{Calculated polarization coefficients for selected LuOH$^+$ bending levels at $E=50$ V/cm, with levels indexed in ascending order of energy. Here for absolute difference $\Delta E = E_{\mathrm{new}} - E_{\mathrm{old}}$ and the same for polarization coefficients, and for relative $\delta P = \Delta P/P_{\mathrm{old}} \cdot 100$.}
    \label{fig:pol_50}
\end{figure}

\begin{figure}[tbp]
  \includegraphics[width=\linewidth]{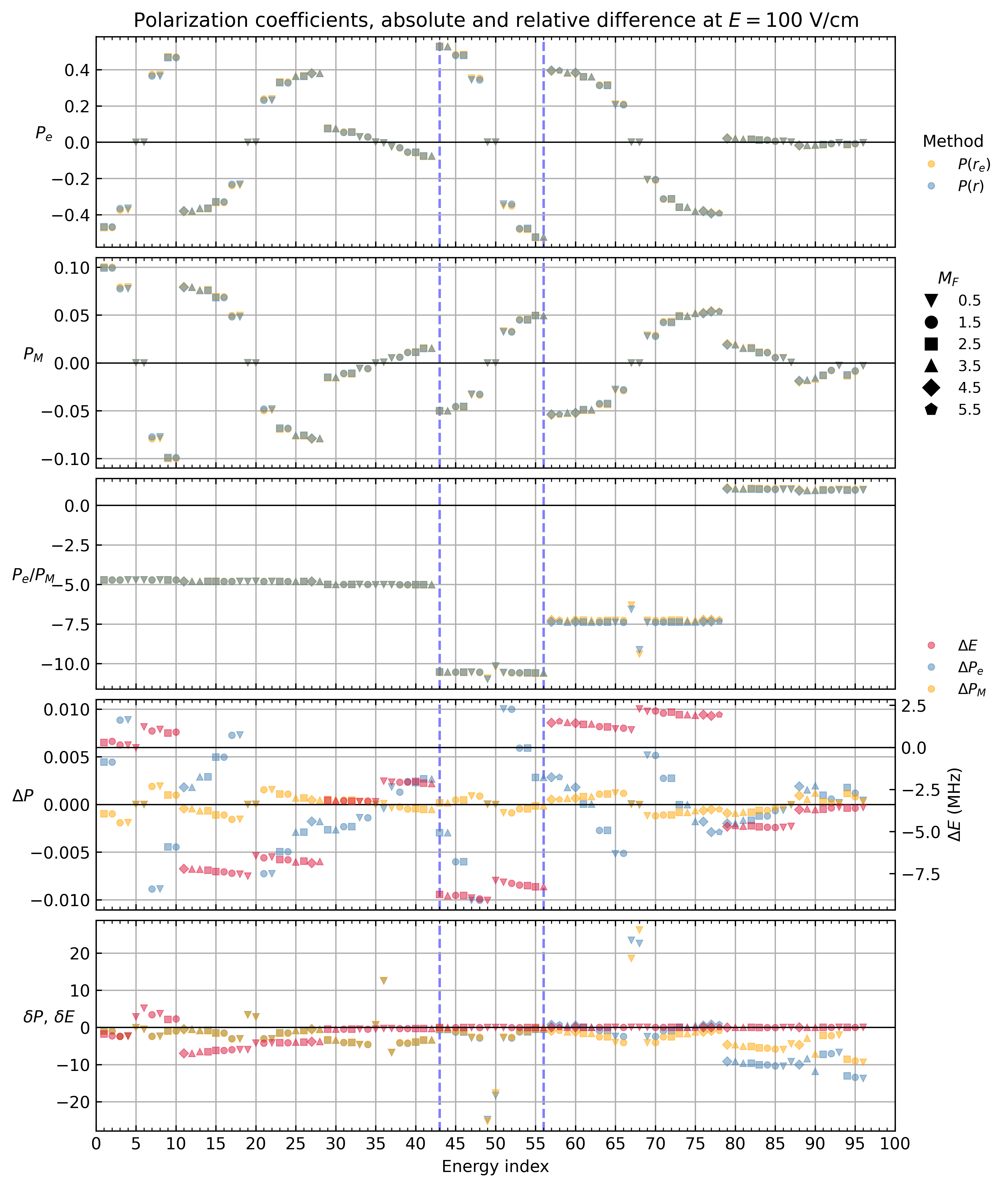}
  \caption{Calculated polarization coefficients for selected LuOH$^+$ bending levels at $E=100$ V/cm, with levels indexed in ascending order of energy. Here for absolute difference $\Delta E = E_{\mathrm{new}} - E_{\mathrm{old}}$ and the same for polarization coefficients, and for relative $\delta P = \Delta P/P_{\mathrm{old}} \cdot 100$.}
  \label{fig:pol_100}
\end{figure}

The polarization coefficients calculated at $E=50$~V/cm and $E=100$~V/cm are shown in Fig. \ref{fig:pol_50} and \ref{fig:pol_100}. The electric polarization coefficient $P_e$
varies approximately between $-0.5$ and $0.5$, whereas the corresponding
magnetic polarization coefficient $P_M$ is smaller in magnitude and remains
within approximately $\pm 0.1$ for the considered states. The overall
dependence of both coefficients on the quantum state is preserved after the
refinement of the spin-rotation contribution.

The differences between the results obtained with the two parameter sets are generally small. The corresponding energy shifts are typically on the scale of a few MHz, and the relative changes of the polarization coefficients remain small and negative for most of the considered states. After excluding those states with very small absolute values of the polarization coefficients, where even a small absolute change produces an enhanced relative difference, the mean relative deviations of $P_e$ and $P_M$ amount to $-2.8\%$ and $-3.7\%$ at $E=50$~V/cm and to $-1.8\%$ and $-2.5\%$ at $E=100$~V/cm, respectively.

To extract the MQM contribution, the experiment requires measurements at
least two different hyperfine levels, with the polarization coefficients $P_M$ as large as possible. The contributions of the eEDM and MQM can be distinguished owing to their different dependences on the hyperfine-structure level.
From Fig. \ref{fig:pol_50} and \ref{fig:pol_100} only four distinct values of the ratio $P_e/P_M$ are found among the considered levels. Levels in the range 29--42, located close to $700$~MHz, have small polarizations and can be excluded. Levels in the range 79--96, lying above $32300$~MHz, have $P_M$ close to $P_e$ and yield another positive ratio, but their polarization coefficients are also small.
Among the remaining levels the largest ratio separation is achieved by the pair $(1,43)$: its ratios $P_e/P_M = −4.71$ and $−10.52$ differ by more than a factor of two, while level 1 has the largest $|P_M|$ and level 43 the largest $|P_e|$
among the candidates (see Table \ref{tab:selected_pol}). The partner levels (components of $\ell$-doublets) 1 and 9 (43 and 55) have almost identical magnitudes of $P_e$ and $P_M$ but opposite signs, i.e. they differ only by the sign of the polarizing field direction and can be used to suppress the systematics. The same sets of levels, ratio values and sign mirroring are obtained at $E = 50$ V/cm, so the recommendation is insensitive to the field strength in the considered range.

\begin{table}[htbp]
\centering
\caption{Calculated energies and polarization coefficients for selected hyperfine levels of LuOH$^+$ at an external electric field of $E=100$~V/cm. The ratio $P_e/P_M$ is also given.}
\label{tab:pol}
\begin{tabular}{rlrrrr}
\hline
No & $M_F$ &  $E$ (MHz)  &    $P_e$   &   $P_M$    &   ratio \\ \hline
 1 & 2.5   &  -15.62     & -0.4670  &  0.0991  & -4.71 \\
 9 & 2.5   &   40.15     &  0.4661  & -0.0989  & -4.71 \\
43 & 2.5   &   31822.86  &  0.5264  & -0.0500  &-10.53 \\
55 & 2.5   &   31880.91  & -0.5227  &  0.0494  &-10.58 \\
57 & 4.5   &   32027.96  &  0.3959  & -0.0538  & -7.37 \\
77 & 4.5   &   32103.97  & -0.3938  &  0.0536  & -7.34 \\
79 & 4.5   &   32309.79  &  0.0197  &  0.0189  &  1.04 \\
88 & 4.5   &   32336.60  & -0.0171  & -0.0186  &  0.92 \\ \hline
\end{tabular}
\label{tab:selected_pol}
\end{table}

\section{Conclusion}
A reduced two-dimensional model has been constructed and calibrated against a full three-dimensional rovibrational calculation for LuOH$^+$. The optimized effective parameters reproduce the key spectroscopic constants of the reference calculation and make it possible to study the polarization coefficients at substantially lower computational cost. The present results suggest that this parameterized 2D model is a practical tool for efficient exploration of the sensitivity of LuOH$^+$ to $P, T$-odd interactions. 
At the same time, the comparison with the full 3D treatment shows that the reduced model should be used with care when quantitative accuracy beyond the calibrated observables is required.

\section*{Conflict of Interest}
The authors declare that there is no conflict of interest, either existing or potential.
\section*{Author Contributions}
A.N. Petrov proposed the idea, supported the calculations, and interpreted the results. I.P. Kurchavov performed calculations of polarization coefficients, was responsible for optimization, and analyzed the results. L.V. Skripnikov provided electronic-vibrational matrix element calculation and tested over basis sets.
\section*{Acknowledgments}
The authors thank colleagues and computational facilities that supported this work.
\section*{Funding}
Electronic matrix element calculations have been carried out using computing resources of the federal collective usage center Complex for Simulation and Data Processing for Mega-science Facilities at National Research Centre ``Kurchatov Institute'', \url{http://ckp.nrcki.ru/}. Calculations of the molecular spectrum of LuOH$^+$ are supported by the Russian Science Foundation grant no. 24-12-00092 (\url{https://rscf.ru/project/24-12-00092/}).
The compact basis set construction was supported by the Foundation for the Advancement of Theoretical Physics and Mathematics ‘BASIS’ Grant according to Project No. 24-1-1-36-1.

\printbibliography[heading=bibintoc,title={References}]

\end{document}